\documentclass[10pt]{article}
\usepackage[dvipsnames, svgnames, x11names]{xcolor}
\usepackage{amssymb,latexsym,amsmath,epsfig,amsthm} 
\usepackage{txfonts}
\usepackage[colorlinks=true, linkcolor=Cerulean, citecolor=Orchid]{hyperref}
\usepackage{enumerate}
\usepackage{booktabs}
\usepackage{float}
\usepackage{placeins}
\usepackage{authblk}

\renewcommand{\Affilfont}{\normalfont\small}
\newcommand{\comark}{,*}

\makeatletter

\renewcommand{\AB@affilsepx}{%
  \protect\\[0.65em]\protect\Affilfont
}

\renewcommand{\@maketitle}{%
  \newpage
  \null
  \vskip 0.4em
  \begin{center}%
    \let\footnote\thanks
    {\LARGE\@title\par}%
    \vskip 1.3em
    {\large\lineskip .5em
      \begin{tabular}[t]{c}
        \@author
      \end{tabular}\par}%

\vskip 0em
{\normalfont\normalsize\ttfamily
 \{yingshi,dengyp\}@amss.ac.cn\par}%

\vskip 0.8em

{\normalfont\large\@date\par}%

  \end{center}%
  \par
  \vskip -0.3em
}
\makeatother

\theoremstyle{plain}
\newtheorem{theorem}{Theorem}
\newtheorem{lemma}{Lemma}

\newtheorem{corollary}{Corollary}

\newtheorem{result}{Result}
\newtheorem{fact}{Fact}

\theoremstyle{definition}
\newtheorem*{notation}{Notations}
\newtheorem*{structure}{Structure of the paper}

\newtheorem{remark}{Remark}
\newtheorem{definition}{Definition}

\title{Generalized bent functions: applications to
conjectures of Do Duc and Schmidt}

\author[1,2\comark]{Shi Ying}
\author[1,2]{Yingpu Deng}

\affil[1]{State Key Laboratory of Mathematical Sciences,
Academy of Mathematics and Systems Science,
Chinese Academy of Sciences, Beijing 100190,
People's Republic of China}

\affil[2]{School of Mathematical Sciences,
University of Chinese Academy of Sciences,
Beijing 100049, People's Republic of China}

\date{October 18, 2026}

\begin{document}

\maketitle

\begingroup
\renewcommand{\thefootnote}{\fnsymbol{footnote}}
\footnotetext[1]{Corresponding author.}
\endgroup

\vspace{0.5 em}

\centerline{\bfseries\large Abstract}

\vskip 5pt


In this paper, we apply known and newly established results on
generalized bent functions to address conjectures of Do Duc and
Schmidt. We first prove that generalized bent functions from
$\mathbb{Z}_n$ to $\mathbb{Z}_h$ do not exist when
$n \equiv 2 \pmod{4}$ and $4 \nmid h$. Equivalently, a
$\mathrm{BH}(\mathbb{Z}_n,h)$ matrix with
$n \equiv 2 \pmod{4}$ can exist only if $4 \mid h$. This establishes the necessity of condition (ii) in Conjecture 3.1 of Do Duc (Des. Codes Cryptogr. 88 (2020), 73-90). In particular, taking $n=h=q$
proves the nonexistence of generalized bent functions from
$\mathbb{Z}_q$ to $\mathbb{Z}_q$ for every
$q \equiv 2 \pmod{4}$. This generalizes both Ikeda's earlier
nonexistence theorem, which assumes that every prime divisor of
$q/2$ is self-conjugate modulo $q/2$, and a recent result of the
authors for $q=2\cdot 3^a\cdot 7^b$ with $a,b\geq 1$. We then combine known constructions of generalized bent functions
with Schmidt's theorem on asymptotically optimal Boolean functions
via the Chinese remainder theorem. We prove that, for every fixed integer modulus greater than one,
there exist multivariate functions whose Fourier-based nonlinearity
is arbitrarily close to the ideal level attained by generalized bent
functions, provided the number of variables is sufficiently large. This proves
Schmidt's conjecture on asymptotically optimal nonlinearity.

\vskip 5pt


\noindent

\pagestyle{myheadings}

 \thispagestyle{empty}
 \baselineskip=12.875pt
 \vskip 17pt

\section{Introduction} \label{section_introduction}

Bent functions were introduced by Rothaus \cite{Rothaus_bent_functions} as Boolean functions attaining the maximum possible distance from affine Boolean functions. Owing to their connections with coding theory, cryptography, and combinatorics, bent functions have attracted considerable research interest over the past decades. We refer the reader to \cite{Survey_Bent_functions} for a comprehensive survey of the subject.

The notion of bent functions has since been extended in various directions, giving rise to several generalizations; see \cite{Survey_GBF,Survey_GBF_2} for surveys. These generalized notions are also closely related to a variety of combinatorial structures, as discussed, for instance, in \cite{GBF_and_combinatorics,Survey_GBF_2,Schmidt_combinatorics_subjects}.

In this paper, we use the following definition of generalized bent functions:

\begin{definition} \label{def:GBF}
Let $G$ be a finite abelian group, written multiplicatively,
and let $h\geq 2$ be an integer. Write
$\mathbb{Z}_h=\mathbb{Z}/h\mathbb{Z}$, let $\zeta_h=e^{2 \pi \mathrm{i}/h}$, and denote by
$\widehat{G}=\operatorname{Hom}(G,\mathbb{C}^{\times})$
the group of complex characters of $G$. For a function $f:G\to\mathbb{Z}_h$ and $\chi \in \widehat{G}$, define
\[
    W_{f}(\chi)
    =
    \sum_{x\in G}\zeta_h^{f(x)}\chi(x),
\]
which is, up to the normalization factor $\sqrt{|G|}$, the Fourier coefficient of the function $F(x)=\zeta_{h}^{f(x)}$. The function $f$ is called a generalized bent function
(GBF) if $\left|W_{f}(\chi)\right|^2=|G|$ for all $\chi \in \widehat{G}$.
\end{definition}

\begin{notation}
When $G=\mathbb{Z}_n$, we write the group additively
and use the following notation throughout the paper. Fix $\zeta_{n}=e^{2 \pi \mathrm{i}/n}$. For $\lambda \in \mathbb{Z}_{n}$, let $\chi_{\lambda} \in \widehat{\mathbb{Z}_{n}}$ be the character sending $x \in \mathbb{Z}_{n}$ to $\zeta_{n}^{-\lambda x}$, and write $W_{f}(\lambda)=W_{f}(\chi_{\lambda})$. Thus $W_{f}(\lambda)=\sum_{x \in \mathbb{Z}_{n}} \zeta_{h}^{f(x)} \zeta_{n}^{-\lambda x}$ is an algebraic integer in $\mathbb{Q}(\zeta_{N})$, where $N=\mathrm{lcm}(h,n)$.
\end{notation}

\subsection{Existence problem of GBFs and highly nonlinear functions}

A central problem in the study of generalized bent functions
is to determine their existence for given parameters, and
numerous results have been obtained in this direction.
For the classical case of functions from $\mathbb{Z}_q^m$
to $\mathbb{Z}_q$, i.e. $G=\mathbb{Z}_{q}^{m}$ and $h=q$ in Definition \ref{def:GBF}, Kumar, Scholtz, and Welch
\cite{def_GBF_1985} established the existence of generalized
bent functions whenever $m$ is even or
$q\not\equiv 2\pmod{4}$. The remaining case, where $m$ is
odd and $q\equiv 2\pmod{4}$, attracted considerable
attention, and many partial nonexistence results were
obtained; see, for example,
\cite{Ikeda,FKQ_earliest,Jiang_Deng,Li_Deng,Lv_Li,Schmidt_nonexistence_results}. See also the introduction of \cite{ying_deng2026} for a detailed survey. It used to be believed that no generalized bent functions exist in this parameter regime. Indeed, Kai-Uwe Schmidt remarked in
\cite{highly_nonlinear_functions} that the earlier
nonexistence results provided ``overwhelming evidence
that no bent function exists'' in this case. Recently, however, Li et al.\ \cite{existence_results}
constructed generalized bent functions in this exceptional
case, showing that
the existence problem is more intricate than previously
expected.

In the more general setting of functions from finite abelian
groups to $\mathbb{Z}_h$, the existence problem is
equivalent to that of group-invariant Butson Hadamard
matrices, see Result \ref{res:GBF-Butson} for the details. Significant progress has been made in this
direction. In particular, Tai Do Duc and Bernhard Schmidt
\cite{Duc_Schmidt_2019} established general sufficient
conditions for the existence of $\mathrm{BH}(G,h)$ matrices
using bilinear forms on finite abelian groups, and proved
that these conditions are also necessary when $G$ is cyclic
of prime-power order. Schmidt, Wong, and Xiang
\cite{Schmidt_Wong_Xiang_2021} subsequently obtained
further constructions for various families of abelian
$p$-groups, including cases where $p$ does not divide $h$.

Despite these advances, the existence problem remains
difficult even when the underlying group is cyclic.
Motivated by the sufficient conditions obtained in
\cite{Duc_Schmidt_2019}, Do Duc \cite{DoDuc2020}
conjectured that these conditions are also necessary
for the existence of $\mathrm{BH}(\mathbb{Z}_n,h)$ matrices.
In particular, one of the conjectured necessary conditions
requires $4\mid h$ whenever $n\equiv 2\pmod{4}$.

While the existence problem for generalized bent functions
concerns whether the optimal Fourier-based nonlinearity can
be attained exactly, it is also natural to ask how closely
this optimal value can be approached when generalized bent
functions do not exist. This question was studied for functions from $\mathbb{Z}_{q}^{m}$ to $\mathbb{Z}_{q}$ by Kai-Uwe Schmidt in
\cite{highly_nonlinear_functions}, who investigated the
asymptotic behavior of $\mu(q,m)$
(see Equation \eqref{def_mu_qm} below), the minimum possible value
of the largest modulus of the normalized Fourier coefficients
of functions from $\mathbb{Z}_q^m$ to $\mathbb{Z}_q$.
In particular, he proved that, for every fixed positive
integer $m$, $\mu(q,m)$ tends to $1$ as $q$ tends to
infinity, i.e. $$\lim_{q \to \infty} \ \mu(q,m)=1.$$ Thus, functions with nonlinearity arbitrarily
close to the optimal value exist when the modulus is
sufficiently large, regardless of the existence of
generalized bent functions.

In the same paper, Schmidt conjectured that
$\mu(q,m)$ tends to $1$ as $m$ tends to infinity
for every fixed integer $q\geq 2$, i.e. $$\lim_{m \to \infty} \ \mu(q,m)=1.$$
Via the standard correspondence between Boolean bent functions and first-order Reed-Muller codes \cite{Boolean_function_coding_theory}, the case $q=2$
is equivalent to a conjecture of Patterson and Wiedemann
concerning the covering radius of the first-order
Reed--Muller code. This conjecture was subsequently
proved by Schmidt in \cite{mu(2}, establishing the
asymptotic optimality of Boolean functions, i.e. $\displaystyle \lim_{m \to \infty} \ \mu(2,m)=1$. To the best of our knowledge, the conjecture for general
$q$ has not been explicitly established in the literature.

These two problems, concerning the exact and asymptotic
attainability of optimal Fourier-based nonlinearity,
motivate the results presented in the following subsection.

\subsection{Main results} \label{subsection_contributions}

Our first result considers $G=\mathbb{Z}_{n}$ in Definition \ref{def:GBF}, or in other words, generalized bent functions from $\mathbb{Z}_{n}$ to $\mathbb{Z}_{h}$:

\begin{theorem} \label{thm_main_result_1}
Let $n\equiv 2\pmod{4}$ and $h \geq 2$ be positive integers. Then generalized bent functions from $\mathbb{Z}_{n}$ to $\mathbb{Z}_{h}$ do not exist if $4 \nmid h$.
\end{theorem}

Using the equivalence characterization of generalized bent functions in terms of group-invariant Butson Hadamard matrices in Result \ref{res:GBF-Butson}, we have the following corollary as a direct consequence of Theorem \ref{thm_main_result_1}:

\begin{corollary}\label{corollary_Butson}
Let $n\equiv 2\pmod{4}$ and $h \geq 2$ be positive integers. If a
$\mathrm{BH}(\mathbb{Z}_n,h)$ matrix exists,
then $4\mid h$. In particular, condition~(ii)
in the necessity direction of Do Duc's
Conjecture~3.1 \cite{DoDuc2020} holds.
\end{corollary}

Our second result considers the asymptotic nonlinearity of
functions from $\mathbb{Z}_q^m$ to $\mathbb{Z}_q$.
Following Schmidt \cite{highly_nonlinear_functions}, for
integers $q\geq 2$ and $m\geq 1$, define

\begin{equation} \label{def_mu_qm}
    \mu(q,m)
    =
    q^{-m/2}
    \min_{f:\mathbb{Z}_q^m\to\mathbb{Z}_q}
    \max_{\chi\in\widehat{\mathbb{Z}_q^m}}
    |W_{f}(\chi)|,
\end{equation}
where $W_{f}(\chi)$ is as in Definition~\ref{def:GBF} for $h=q$ and $G=\mathbb{Z}_{q}^{m}$. Note that the value of $\mu(q,m)$ is independent of the choice
of the primitive $q$-th root of unity $\zeta_{q}=e^{2 \pi \mathrm{i}/q}$ used in the
definition of $W_f(\chi)$; see
Remark~\ref{rem:root-choice-nonlinearit}. By Parseval's identity, $\mu(q,m)\geq 1$, with equality
if and only if there exists a generalized bent function
from $\mathbb{Z}_q^m$ to $\mathbb{Z}_q$.
Using the Chinese remainder theorem and known constructions
of generalized bent functions, we obtain the following
comparison with the Boolean case.

\begin{theorem}\label{thm_main_result_2}
For all integers $q\geq 2$ and $m\geq 1$, we have
\[
    1\leq \mu(q,m)\leq \mu(2,m).
\]
\end{theorem}

Combining Theorem~\ref{thm_main_result_2} with Schmidt's
theorem on asymptotically optimal Boolean functions
\cite[Theorem~1]{mu(2}, which shows that $\displaystyle \lim_{m\to\infty} \ \mu(2,m)=1$, we obtain the following
corollary.

\begin{corollary}\label{corollary_Schmidt}
For every integer $q\geq 2$, we have
\[
    \lim_{m\to\infty} \ \mu(q,m)=1.
\]
This proves the conjecture proposed by Schmidt in
\cite[p.~666]{highly_nonlinear_functions}.
\end{corollary}

Thus, for every integer $q \geq 2$, asymptotically optimal nonlinearity regarding functions from $\mathbb{Z}_{q}^{m}$ to $\mathbb{Z}_{q}$ is achievable
even when corresponding generalized bent functions do not exist.

\begin{structure}
The remainder of the paper is organized as follows.
In Section~\ref{section_results_in_ANT}, we collect
some preliminary results from algebraic number theory,
commutative algebra, and the theory of generalized bent
functions. In Section \ref{proof_of_thm2} we prove Theorem \ref{thm_main_result_1} and discuss its
implications in group-invariant Butson Hadamard matrices and Do Duc's conjecture \cite{DoDuc2020}. In Section \ref{section_highly_nonlinear} we prove Theorem \ref{thm_main_result_2} and Corollary \ref{corollary_Schmidt}, solving Schmidt's conjecture on asymptotically optimal nonlinearity. Finally, we conclude the paper in
Section~\ref{section_conclusion}.
\end{structure}

\section{Preliminaries on algebraic number theory, commutative algebra and GBFs} \label{section_results_in_ANT}

The proof of our main results involves some classical aspects of algebraic number theory, mainly the basic arithmetic (prime decomposition and valuation) of number fields. Some auxiliary lemmas of Theorem \ref{thm_main_result_1} also involve some results in commutative algebra, mainly the basic facts about localization of rings. The readers may consult, for example, \cite{NumberFieldsMarcus}, \cite{milneANT}, \cite{Neukirch_ANT} and \cite{commutative_algebra} for reference. In this section we list some useful facts with references of their proofs, and prove some lemmas which will be used in the following parts of the paper.

\subsection{Some useful facts in algebraic number theory}

\begin{notation}
Throughout the paper, for a number field $K$ and $x \in K$, we let $(x)$ denote $x \mathcal{O}_{K}$, the principal fractional ideal generated by $x$. If $K / \mathbb{Q}$ is a Galois extension and $K \nsubseteq \mathbb{R}$, then the map of complex conjugation (denoted by $\sigma$) is an element of order $2$ in $\mathrm{Gal}(K / \mathbb{Q})$. For each ideal $I \subset \mathcal{O}_{K}$, we use $\overline{I}$ to denote $\sigma(I)$. For a ring $R$, we let $R^{*}$ denote the units in $R$ (in particular, $K^{*}=K-\{ 0 \}$ for a field $K$).
\end{notation}

\begin{fact} \cite[Corollary 3.9]{Neukirch_ANT} \label{fact_unique_factorization_of_ideals}
Let $K$ be a number field. Then every fractional ideal $\mathfrak{a}$ of $K$ admits a unique representation as a product $\mathfrak{a}=\prod_{\mathfrak{p}} \mathfrak{p}^{v_{\mathfrak{p}}}$ with $v_{\mathfrak{p}} \in \mathbb{Z}$ and $v_{\mathfrak{p}}=0$ for almost all $\mathfrak{p}$, where the product is taken over all nonzero prime ideals of $\mathcal{O}_{K}$.
\end{fact}

\begin{fact} \cite[Page 96]{milneANT} \label{fact_valuation_induced_by_prime_ideals}
Let $K$ be a number field and $x \in K^{*}$. For a prime ideal $\mathfrak{p}$ of $\mathcal{O}_{K}$, let $v(x)$ be the power of $\mathfrak{p}$ in $(x)$, which is uniquely determined by Fact \ref{fact_unique_factorization_of_ideals}. Let $v(0)=\infty$. Then $v$ is a normalized discrete valuation on $K$, and it holds that $v(x+y) \geq \min \{ v(x),v(y) \}$ for all $x,y \in K$. If $v(x) \neq v(y)$, then $v(x+y)=\min \{v(x),v(y) \}$.
\end{fact}

In the literature, we use $v_{\mathfrak{p}}$ to denote the above valuation induced by $\mathfrak{p}$.

\begin{fact} \cite[Thm 26]{NumberFieldsMarcus} \label{fact_factorization_rules_of_primes_in_cyclotomic_fields}
    Let $N \nequiv 2 \ (\mathrm{mod} \ 4)$ be an integer and $K=\mathbb{Q}(\zeta_N)$. Let $\varphi$ denote the Euler function, with $\varphi(1)=1$. Let $p$ be a prime and $N=p^{l} N^{\prime}$ with $p \nmid N^{\prime}$, $l \geq 0$. Let $f$ be the multiplicative order of $p$ in ${(\mathbb{Z} / N^{\prime} \mathbb{Z})}^{*}$, i.e. the smallest positive integer $t$ such that $p^{t} \equiv 1 \ (\mathrm{mod} \ N^{\prime})$. Then $p \mathcal{O}_K=(\mathfrak{p}_1 \mathfrak{p}_2 \cdots \mathfrak{p}_g)^{e}$, where $\mathfrak{p}_1,\mathfrak{p}_2,\cdots,\mathfrak{p}_g$ are distinct prime ideals in $\mathcal{O}_K$, each having inertial degree $f$; $e=\varphi(p^l)$ and $g=\frac{\varphi(N^{\prime})}{f}$.
\end{fact}

\begin{lemma} \label{lemma_characterization_of_2_support}
Let $N$, $n$ and $L$ be odd positive integers. Let $K=\mathbb{Q}(\zeta_{N})$ and $\mathfrak{p}$ be a prime ideal of $\mathcal{O}_{K}$ lying above $2$. Let $x_1, x_2 \in \mathcal{O}_{K}$ be such that $x_{1} \overline{x_1}=x_{2} \overline{x_{2}}={(2L)}^{n}$ and $2 \ | \ x_1+x_2$. Then $v_{\mathfrak{p}}(x_1)>0 \Leftrightarrow v_{\mathfrak{p}}(x_2)>0$. In particular, if $n=1$, for $i=1,2$, let $(x_{i})=\mathfrak{a}_{i} \mathfrak{b}_{i}$ with $\mathfrak{a}_{i}$ the product of prime ideals lying above $2$ and $\mathfrak{b}_{i}$ the product of prime ideals lying above prime factors of $L$, then $\mathfrak{a}_{1}=\mathfrak{a}_{2}$.
\end{lemma}

\begin{proof}
This lemma has been stated in similar forms in many relevant papers, for example page 114 of \cite{Ikeda}. For the sake of completeness we give a proof here. First we note that, for the particular case of $n=1$, since $2$ is unramified in $K$ by Fact \ref{fact_factorization_rules_of_primes_in_cyclotomic_fields}, it follows that $v_{\mathfrak{p}}(x_i)$ is either $0$ or $1$ for $i=1,2$. Thus, if the general statement is true, then it would force $\mathfrak{a}_{1}$ and $\mathfrak{a}_{2}$ to be equal. For the general statement, it suffices to show that $v_{\mathfrak{p}}(x_1)>0$ implies $v_{\mathfrak{p}}(x_2)>0$ by symmetry. By Fact \ref{fact_factorization_rules_of_primes_in_cyclotomic_fields} we have that $v_{\mathfrak{p}}(2)=1$, so $v_{\mathfrak{p}}(x_1+x_2) \geq 1$ since $2 \ | \ x_1+x_2$. By Fact \ref{fact_valuation_induced_by_prime_ideals} we have that $v_{\mathfrak{p}}(x_{2})=v_{\mathfrak{p}}(x_1+x_2-x_1) \geq \min \{ v_{\mathfrak{p}}(x_1+x_2), v_{\mathfrak{p}}(-x_1) \} \geq 1$, which completes the proof.
\end{proof}

\begin{lemma} \label{lemma_equivalent_characterization_of_the_localization}
Let $K$ be a number field. Let $S=\mathbb{Z}-2 \mathbb{Z}$ be the set of odd integers, and let $R=S^{-1} \mathcal{O}_{K}$ be the localization of $\mathcal{O}_{K}$ at $S$. Then $R=\{ x \in K \ | \ x=\frac{\gamma}{m} \ \text{for some} \ \gamma \in \mathcal{O}_{K} \ \text{and} \ m \in S \}$ by definition. Then the following hold for all $x \in K$:

\begin{enumerate}
    \item $x \in R$ iff $v_{\mathfrak{p}}(x) \geq 0$ for each prime $\mathfrak{p} \subset \mathcal{O}_{K}$ lying above $2$.
    \item $x \in R^{*}$ iff $v_{\mathfrak{p}}(x)=0$ for each prime $\mathfrak{p} \subset \mathcal{O}_{K}$ lying above $2$.
\end{enumerate}
\end{lemma}

\begin{proof}
If $x \in R$, then let $x=\frac{\gamma}{m}$ with $\gamma \in \mathcal{O}_{K}$ and $m \in S$ an odd integer. Let $\mathfrak{p}$ be a prime of $\mathcal{O}_{K}$ lying above $2$. Then $v_{\mathfrak{p}}(\gamma) \geq 0$ and $v_{\mathfrak{p}}(m)=0$, so $v_{\mathfrak{p}}(x) \geq 0$. On the other hand, assume that $x \in K^{*}$ is such that $v_{\mathfrak{p}}(x) \geq 0$ for each prime $\mathfrak{p}$ lying above $2$. Let $\Lambda$ be the set of prime ideals $\mathfrak{q} \subset \mathcal{O}_{K}$ such that $v_{\mathfrak{q}}(x)<0$. Then $\Lambda$ does not contain prime ideals lying above $2$, so there exists an odd integer $L$ such that $v_{\mathfrak{q}}(L)+v_{\mathfrak{q}}(x) \geq 0$ for each $\mathfrak{q} \in \Lambda$. Thus $Lx \in \mathcal{O}_{K}$ since it has nonnegative valuation at every prime ideal of $\mathcal{O}_{K}$, and $x=\frac{Lx}{L} \in R$. This completes the proof of the first assertion. 

Assume that $x \in R^{*}$, then let $y \in R$ be such that $xy=1$. For each prime ideal $\mathfrak{p}$ lying above $2$, $v_{\mathfrak{p}}(x)+v_{\mathfrak{p}}(y)=0$ while both of them are nonnegative, which forces $v_{\mathfrak{p}}(x)=0$. On the other hand, if $v_{\mathfrak{p}}(x)=0$ for each prime $\mathfrak{p} \subset \mathcal{O}_{K}$ lying above $2$, then $x \neq 0$ and $v_{\mathfrak{p}}(\frac{1}{x})=0$ for each prime $\mathfrak{p}$ lying above $2$. By the first assertion $\frac{1}{x} \in R$, hence $x \in R^{*}$, which completes the proof.
\end{proof}

\subsection{Equivalent characterizations and basic properties of GBFs}

Following \cite[Section~2]{Schmidt_nonexistence_results},
for $X=\sum_{x\in G}c_xx\in\mathbb{C}[G]$, we write $X^{(-1)}=\sum_{x\in G}\overline{c_x}\,x^{-1}$. We extend each character of $G$ linearly to
$\mathbb{C}[G]$ and denote the identity element of $G$
by $1_G$. The following result characterizes generalized bent functions in terms of group-ring equations and the zero out-of-phase autocorrelation condition.

\begin{result} \label{lem:GBF-group-ring}
Let $G$, $h$, and $\zeta_h$ be as in
Definition~\ref{def:GBF}, and let $f:G\to\mathbb{Z}_h$.
Set
\[
    D_f
    =
    \sum_{x\in G}\zeta_h^{f(x)}x
    \in\mathbb{Z}[\zeta_h][G].
\]
Then $f$ is a generalized bent function if and only if
\begin{equation}\label{eq:GBF-group-ring}
    D_fD_f^{(-1)}=|G|1_G.
\end{equation}
Equivalently, $f$ is a generalized bent function if and only if
\begin{equation}\label{eq:GBF-autocorrelation}
    \sum_{x\in G}\zeta_h^{f(gx)-f(x)}=0
    \qquad\text{for every }g\in G\setminus\{1_G\}.
\end{equation}
\end{result}

\begin{proof}
The following characterization follows by the same argument as
\cite[Proposition~2]{Schmidt_nonexistence_results}, applied to
functions from an arbitrary finite abelian group to $\mathbb{Z}_h$.
The first equivalence follows from the Fourier inversion
formula \cite[Result~1]{Schmidt_nonexistence_results}, since
$\chi(D_fD_f^{(-1)})=|W_{f}(\chi)|^2$
for every $\chi\in\widehat{G}$.
The second follows by comparing coefficients in Eq.
\eqref{eq:GBF-group-ring}.
\end{proof}

\begin{remark}\label{rem:choice-of-primitive-root}
The equivalent characterizations established in the above result show that the generalized bent property in Definition~\ref{def:GBF}
is independent of the specific choice of $\zeta_{h}=e^{2 \pi \mathrm{i}/h}$. Indeed, let $\eta_h=\zeta_h^a$ be another primitive
$h$-th root of unity, where $\gcd(a,h)=1$, and let
$\sigma_a\in
\operatorname{Gal}(\mathbb{Q}(\zeta_h)/\mathbb{Q})$
be determined by $\sigma_a(\zeta_h)=\eta_h$.
For every $g\in G$, we have
\[
    \sum_{x\in G}\eta_h^{f(gx)-f(x)}
    =
    \sigma_a\!\left(
        \sum_{x\in G}\zeta_h^{f(gx)-f(x)}
    \right).
\]
Since $\sigma_a$ is an automorphism, the sum on the left
vanishes if and only if the sum inside the parentheses
vanishes. The assertion therefore follows from Eq.
\eqref{eq:GBF-autocorrelation}.
\end{remark}

\begin{remark} \label{rem:root-choice-nonlinearit}
We discuss the choice of $\zeta_{h}=e^{2 \pi \mathrm{i}/h}$ in Definition \ref{def:GBF} in greater detail. For a function from $G$ to $\mathbb{Z}_{h}$ and a primitive $h$-th root of unity $\eta$, write \[
    W_{f,\eta}(\chi)
    =
    \sum_{x\in G}\eta^{f(x)}\chi(x)
    \quad \text{and} \quad
    M_\eta(f)
    =
    \max_{\chi\in\widehat{G}}
    |W_{f,\eta}(\chi)|.
\]
Then the above remark states that if $f$ is generalized bent, then $M_{\eta}(f)=\sqrt{|G|}$ for all primitive $h$-th root of unity, i.e. the value of $M_{\eta}(f)$ is irrelevant to the specific choice of $\eta$. However, this property need not hold when $f$ is not generalized bent. Indeed, the value $M_\eta(f)$ for a
fixed function $f:G\to\mathbb{Z}_h$ may depend on the choice
of $\eta$, even when $G=\mathbb{Z}_h$. For example, consider
\[
    f:\mathbb{Z}_5\longrightarrow\mathbb{Z}_5,
    \quad
    f(x)=
    \begin{cases}
        0, & x=0,\\
        1, & x\neq 0.
    \end{cases}
\]
Let $\chi_0$ denote the trivial character of $\mathbb{Z}_5$.
Then $W_{f,\eta}(\chi_0)=1+4\eta$. For every nontrivial character $\chi\neq\chi_0$, the
orthogonality relations for characters give $$W_{f,\eta}(\chi)=1+\eta\sum_{x\neq 0}\chi(x)=1-\eta.$$
Since $|1+4\eta|\geq 3>2\geq |1-\eta|$, the maximum is attained at the trivial character. Consequently, $$M_\eta(f)^2=|1+4\eta|^2=17+8\operatorname{Re}(\eta).$$
Now let $\zeta=e^{2\pi\mathrm{i}/5}$. Since $\operatorname{Re}(\zeta)=\frac{\sqrt{5}-1}{4}$ and $\operatorname{Re}(\zeta^2)=-\frac{\sqrt{5}+1}{4}$, we obtain $M_\zeta(f)^2=15+2\sqrt{5}$ and $M_{\zeta^2}(f)^2=15-2\sqrt{5}$. Thus $M_\zeta(f)\neq M_{\zeta^2}(f)$.

Nevertheless, we stress that, the minimum of $M_\eta(f)$ over all functions from $G$ to $\mathbb{Z}_{h}$ is independent of the choice of $\eta$. Indeed, for
$\gcd(a,h)=1$, we have
\[
    M_{\eta^a}(f)=M_\eta(af),
\]
and multiplication by $a$ permutes the set of all functions
from $G$ to $\mathbb{Z}_h$, so $$\min_{f: G \to \mathbb{Z}_{h}} M_{\eta^{a}}(f)=\min_{f: G \to \mathbb{Z}_{h}} M_{\eta}(f).$$
This is of particular significance for the discussions regarding highly nonlinear functions from $\mathbb{Z}_{q}^{m}$ to $\mathbb{Z}_{q}$. When a $q$-th primitive root of unity is fixed to be $\zeta_{q}=e^{2 \pi \mathrm{i}/q}$ and is clear in the context, we may write $W_{f,\zeta_{q}}(\chi)=W_{f}(\chi)$ as in Definition \ref{def:GBF} and write
\begin{equation} \label{def_Mf}
M(f)=\max_{\chi \in \widehat{\mathbb{Z}_{q}^{m}}} |W_{f}(\chi)|
\end{equation}
for simplicity.
\end{remark}

Using Definition \ref{def:GBF}, group-invariant Butson Hadamard matrices can be formulated in terms of generalized bent functions. We first recall the following definition of group-invariant Butson Hadamard matrices:

\begin{definition} \label{def_Butson}
An $n \times n$ matrix $H$ is a Butson matrix of
type $\mathrm{BH}(n,h)$ if its entries are $h$-th roots of unity and
$HH^*=nI_n$. Let $G$ be a finite abelian group of order $n$.
A matrix $H=(H_{x,y})_{x,y\in G}$ is called $G$-invariant if
$H_{x+g,y+g}=H_{x,y}$ for all $x,y,g\in G$. A $G$-invariant
$\mathrm{BH}(n,h)$ matrix is denoted by $\mathrm{BH}(G,h)$. In particular, $\mathrm{BH}(\mathbb Z_n,h)$ matrices
are precisely circulant Butson matrices. 
\end{definition}

The following result makes the correspondence between generalized
bent functions and group-invariant Butson Hadamard matrices
explicit.

\begin{result} \label{res:GBF-Butson}
Let $G$ be a finite abelian group, written additively, let
$h\geq 2$ be an integer, and fix a primitive $h$th root of
unity $\zeta_h$.
The assignment $$f \mapsto H_f:=\left(\zeta_h^{f(x-y)}\right)_{x,y\in G}$$
defines a one-to-one correspondence between generalized bent
functions $f:G\to\mathbb{Z}_h$ and $\mathrm{BH}(G,h)$
matrices whose rows and columns are indexed by $G$.

Explicitly, given a $\mathrm{BH}(G,h)$ matrix
$H=(H_{x,y})_{x,y\in G}$, the corresponding function
$f_H:G\to\mathbb{Z}_h$ is uniquely determined by
\[
    \zeta_h^{f_H(g)}=H_{0,-g}
    \quad\text{for every }g\in G,
\]
where $0$ denotes the identity element of $G$.
\end{result}

\begin{proof}
By \cite[Lemma~12.2.1]{Schmidt_combinatorics_subjects},
applied with $a_g=\zeta_h^{f(g)}$, the matrix $H_f$ is a
$\mathrm{BH}(G,h)$ matrix if and only if
\[
    \left|
        \sum_{g\in G}\zeta_h^{f(g)}\chi(g)
    \right|^2
    =|G|
    \qquad\text{for every }\chi\in\widehat{G}.
\]
By Definition~\ref{def:GBF}, this is precisely the condition
that $f$ is generalized bent. Thus generalized bent functions indeed define group-invariant Butson Hadamard matrices via the assignment above, and it remains to show that each group-invariant Butson Hadamard matrix also defines a generalized bent function. Let $H$ be a $\mathrm{BH}(G,h)$ matrix.
Since $\zeta_h$ is primitive and every entry of $H$ is an
$h$th root of unity, the values $f_H(g)\in\mathbb{Z}_h$
are uniquely determined by the displayed formula.
The $G$-invariance of $H$ gives
\[
    H_{x,y}
    =
    H_{0,y-x}
    =
    \zeta_h^{f_H(x-y)}
    \quad\text{for all }x,y\in G.
\]
Thus $H=H_{f_H}$, and the equivalence established above shows
that $f_H$ is generalized bent, which also proves the claimed bijection.
\end{proof}

\begin{lemma}\label{lemma_autocorelation_of_GBF}
Let $G$ be a finite abelian group, let $h\geq 2$ be an integer,
and let $f:G\to\mathbb{Z}_h$ be a generalized bent function. Then
\[
    \sum_{\chi\in\widehat{G}}
    W_{f}(\chi) \cdot \overline{W_f(\chi\psi)}
    =0
    \quad
    \text{for every }\psi\in\widehat{G}\setminus\{\chi_0\},
\]
where $\chi_0$ denotes the trivial character of $G$ and $(\chi\psi)(x)=\chi(x)\psi(x)$ for all $x\in G$.

In particular, take $G=\mathbb{Z}_{n}$ and recall the notation $W_{f}(\lambda)=\sum_{x \in \mathbb{Z}_{n}} \zeta_{h}^{f(x)} \zeta_{n}^{-\lambda x}$ introduced after Definition \ref{def:GBF}. Then for $0 \neq v \in \mathbb{Z}_{n}$, $$\sum_{\lambda \in \mathbb{Z}_{n}} W_{f}(\lambda) \cdot \overline{W_{f}(\lambda+v)}=0.$$
\end{lemma}

\begin{proof}
Fix a nontrivial character $\psi\in\widehat{G}$.
By the orthogonality relations for characters \cite[Theorem 4.7]{Elementary_methods_in_number_theory},
\[
    \sum_{\chi\in\widehat{G}}
    \chi(x) \ \overline{\chi(y)}
    =
    \begin{cases}
        |G|, & x=y,\\
        0,   & x\neq y.
    \end{cases}
\]
Therefore,
\[
\begin{aligned}
    &\sum_{\chi\in\widehat{G}}
    W_{f}(\chi) \cdot \overline{W_f(\chi\psi)}
    =
    \sum_{\chi\in\widehat{G}}
    \sum_{x,y\in G}
    \zeta_h^{f(x)-f(y)}
    \chi(x) \ \overline{\chi(y)} \ \overline{\psi(y)}\\
    &=
    \sum_{x,y\in G}
    \zeta_h^{f(x)-f(y)} \ \overline{\psi(y)} \
    \sum_{\chi\in\widehat{G}}
    \chi(x) \ \overline{\chi(y)}
    =
    |G|\sum_{x\in G}\overline{\psi(x)}
    =0,
\end{aligned}
\]
where the last equality follows from the nontriviality of $\psi$.
\end{proof}

\begin{remark}
The conclusion of Lemma~\ref{lemma_autocorelation_of_GBF}
holds, in fact, for every function $f:G\to\mathbb{Z}_h$,
whether or not it is generalized bent, since the proof uses
only the fact that $|\zeta_h^{f(x)}|=1$ for all $x\in G$.
For the trivial character $\psi=\chi_0$, the same computation
gives $\sum_{\chi\in\widehat{G}}|W_{f}(\chi)|^2=|G|^2$.
\end{remark}

\begin{lemma} \label{lemma_multiple_of_2}
Let $G=\mathbb{Z}_{n}$ in Definition \ref{def:GBF} and let $f$ be such a GBF. Let $N=\mathrm{lcm}(n,h)$ and let $K=\mathbb{Q}(\zeta_{N})$. If $e \in \mathbb{Z}_{n}$ has additive order $2$, then for all $\lambda \in \mathbb{Z}_{n}$, $2 \ | \ W_{f}(\lambda)+W_{f}(\lambda+e)$ in $\mathcal{O}_{K}$.
\end{lemma}

\begin{proof}
Note that
$$W_{f}(\lambda)+W_{f}(\lambda+e)=2 \displaystyle \sum_{x \in \mathbb{Z}_{n}, xe=0} \zeta_{h}^{f(x)} \zeta_{n}^{-\lambda x}.$$
\end{proof}

\section{\texorpdfstring{Nonexistence of GBFs from $\mathbb{Z}_{n}$ to $\mathbb{Z}_{h}$ and Do Duc's conjecture}{Nonexistence of GBFs from Z/nZ to Z/hZ and Do Duc's conjecture}} \label{proof_of_thm2}

We need the following essential lemma to prove Theorem \ref{thm_main_result_1}.

\begin{lemma} \label{lemma_unified_characterization_of_equiv2_mod4}
Let $N$ and $L$ be odd positive integers, and let $K=\mathbb{Q}(\zeta_{N})$. Let $S=\mathbb{Z}-2 \mathbb{Z}$ be the set of odd integers, and let $R=S^{-1} \mathcal{O}_{K}$ be the localization of $\mathcal{O}_{K}$ at $S$. Let $\alpha, \beta \in \mathcal{O}_{K}$ be such that $\alpha \overline{\alpha}=\beta \overline{\beta}=2L$ and $2 \ | \ \alpha+\beta$. Let $\mu=\frac{\alpha}{\beta}$, then $\mu+{\mu}^{-1}-2=4r$ for some $r \in R$.
\end{lemma}

\begin{remark}
Before proving this lemma, we explain its connection to some previous works. It is proved in \cite{Ikeda} that, if $N=L$ and every prime divisor of $N$ is self-conjugate modulo $N$, then $\mu=1$ or $\mu=-1$, and thus $\mu+{\mu}^{-1}-2=0 \ \text{or} \ -4$, which coincides with the conclusion of the lemma. In \cite{ying_deng2026}, the parameter $N=L=21$ (which is the smallest parameter without self-conjugacy, provided that $N=L$) is considered, and it is proved that $\mu$ must lie in a set $\Lambda$ of $10$ elements. By explicit computation in PARI/GP \cite{PARI}, it is verified in \cite{ying_deng2026} that each $x \in \Lambda$ satisfies the conclusion of the lemma, i.e. the above lemma is true for $N=L=21$. By some additional analysis it is also proved that the above lemma is true for $N=L=3^{a} \cdot 7^{b}$, where $a$ and $b$ are positive integers, see Section 5 of \cite{ying_deng2026} for the details. Thus, the above lemma can be viewed as a generalization and unified characterization of some previously studied properties relying on specific parameters.
\end{remark}

\begin{proof}[Proof of Lemma \ref{lemma_unified_characterization_of_equiv2_mod4}]
By Lemma \ref{lemma_characterization_of_2_support}, we have that $v_{\mathfrak{p}}(\alpha)=v_{\mathfrak{p}}(\beta)$ for each $\mathfrak{p}$ lying above $2$, so $v_{\mathfrak{p}}(\mu)=0$ and hence $\mu \in R^{*}$ by Lemma \ref{lemma_equivalent_characterization_of_the_localization}. Note that $\mu+{\mu}^{-1}-2=\frac{{(\mu-1)}^{2}}{\mu}$, so it suffices to show that $2 \ | \ \mu-1$ in $R$, which is equivalent to $2 \ | \ \mu+1$ in $R$, or equivalently $\frac{\mu+1}{2}=\frac{\alpha+\beta}{2 \beta} \in R$. By Lemma \ref{lemma_equivalent_characterization_of_the_localization}, it suffices to show that $$v_{\mathfrak{p}}(\alpha+\beta) \geq v_{\mathfrak{p}}(\beta)+1$$ for each prime $\mathfrak{p}$ lying above $2$.

We distinguish two cases. If $\mathfrak{p} \nmid (\beta)$, then $v_{\mathfrak{p}}(\beta)=0$, and $v_{\mathfrak{p}}(\alpha+\beta) \geq 1$ since $2 \ | \ \alpha+\beta$ by assumption, and the inequality holds in this case. If $\mathfrak{p} \ | \ (\beta)$, then $\overline{\mathfrak{p}}$ cannot divide $(\beta)$ since $\beta \overline{\beta}=2L$, $2 \nmid L$ and $2$ is unramified in $K$. Thus $v_{\overline{\mathfrak{p}}}(1+\mu)=v_{\overline{\mathfrak{p}}}(\frac{\alpha+\beta}{\beta}) \geq 1$ similar to the first case, so $v_{\mathfrak{p}}(1+\overline{\mu}) \geq 1$. However, we have that $\mu \overline{\mu}=1$, or equivalently $\overline{\mu}={\mu}^{-1}$. Since $v_{\mathfrak{p}}(\mu)=0$, we obtain
$
v_{\mathfrak{p}}(1+\mu)
=
v_{\mathfrak{p}}(\frac{1+\mu}{\mu})
=
v_{\mathfrak{p}}(1+\overline{\mu})
\geq 1.$
Consequently,
$$
v_{\mathfrak{p}}(\alpha+\beta)
=
v_{\mathfrak{p}}(\beta (1+\mu))
=
v_{\mathfrak{p}}(\beta)
+
v_{\mathfrak{p}}(1+\mu)
\geq v_{\mathfrak{p}}(\beta)+1.
$$
This completes the proof.
\end{proof}

Now we apply Lemma \ref{lemma_unified_characterization_of_equiv2_mod4} to prove Theorem \ref{thm_main_result_1} by taking the $\alpha$ and $\beta$ in Lemma \ref{lemma_unified_characterization_of_equiv2_mod4} to be Fourier coefficients $W_{f}(\lambda)$ for appropriate $\lambda \in \mathbb{Z}_{n}$.

\begin{proof}[Proof of Theorem \ref{thm_main_result_1}]
Assume that $f: \mathbb{Z}_{n} \to \mathbb{Z}_{h}$ is a GBF, where $n \equiv 2 \pmod{4}$ and $4 \nmid h$. Write $n=2n_{0}$, then $2 \nmid n_{0}$. Let $h_{0}=h$ if $2 \nmid h$; and let $h_{0}=h/2$ if $h \equiv 2 \pmod{4}$. Let $N=\mathrm{lcm}(n_{0},h_{0})$, then $2 \nmid N$ since both $n_{0}$ and $h_{0}$ are odd. Let $K=\mathbb{Q}(\zeta_{N})$, $S=\mathbb{Z}-2 \mathbb{Z}$ and $R=S^{-1} \mathcal{O}_{K}$.

Recall that $W_{f}(\lambda)=\sum_{x \in \mathbb{Z}_{n}} \zeta_{h}^{f(x)} \zeta_{n}^{-\lambda x}$ is an algebraic integer in $K$. For simplicity we denote $W_{f}(\lambda)=W_{\lambda}$ for $\lambda \in \mathbb{Z}_{n}$ in this proof, and set $\mu_{\lambda}=W_{\lambda+n_{0}} / W_{\lambda}$. By Lemma \ref{lemma_multiple_of_2} we have that $2 \ | \ W_{\lambda}+W_{\lambda+n_{0}}$. Moreover, we have $$W_{\lambda} \overline{W_{\lambda}}=W_{\lambda+n_{0}} \overline{W_{\lambda+n_{0}}}=n=2n_{0},$$ so $W_{\lambda}$ and $W_{\lambda+n_{0}}$ satisfy the conditions for $\alpha$ and $\beta$ in Lemma \ref{lemma_unified_characterization_of_equiv2_mod4}. Hence $$\mu_{\lambda}+\mu_{\lambda}^{-1}-2=4 r_{\lambda}$$ for some $r_{\lambda} \in R$ by the same lemma.

By Lemma \ref{lemma_autocorelation_of_GBF}, we have 
$$\displaystyle \sum_{\lambda=0}^{2n_{0}-1} W_{\lambda} \overline{W_{\lambda+n_{0}}}=0.$$
Replacing $W_{\lambda+n_{0}}$ with $\mu_{\lambda} W_{\lambda}$, we have 
$$\sum_{\lambda=0}^{2n_{0}-1} \ \overline{\mu_{\lambda}}  W_{\lambda}  \overline{W_{\lambda}}=0.$$ By taking conjugate and replacing $W_{\lambda} \overline{W_{\lambda}}$ with $2n_{0}$, we have $$\sum_{\lambda=0}^{2n_{0}-1} \ \mu_{\lambda}=0.$$
Note that $\mu_{\lambda}^{-1}=\mu_{\lambda+n_{0}}$, so we have 
$$\sum_{\lambda=0}^{n_{0}-1} \ \left(\mu_{\lambda}+\mu_{\lambda}^{-1} \right)=0.$$
Replacing $\mu_{\lambda}+\mu_{\lambda}^{-1}$ with $2+4 r_{\lambda}$, we have 
$$4 \ \sum_{\lambda=0}^{n_{0}-1} r_{\lambda}=-2n_{0},$$ so that $-\frac{1}{2}n_{0} \in R$, a contradiction to Lemma \ref{lemma_equivalent_characterization_of_the_localization}. This shows that GBFs from $\mathbb{Z}_{n}$ to $\mathbb{Z}_{h}$ do not exist.
\end{proof}

\begin{remark}
Do Duc's Conjecture~3.1 \cite{DoDuc2020} includes the
circulant Hadamard conjecture as a special case when
$h=2$. The latter conjecture was recently resolved
by OpenAI \cite{OpenAI_CirculantHadamard_2026},
who proved that real circulant Hadamard matrices
exist only in orders $1$ and $4$.
While our result establishes condition~(ii) in the
necessity direction of Do Duc's conjecture as explained in Subsection \ref{subsection_contributions}, the
necessity of condition~(i) remains open in general.
It would be interesting to investigate whether
the techniques developed in
\cite{OpenAI_CirculantHadamard_2026}
could be extended to address condition~(i),
at least for certain families of parameters.
\end{remark}

\section{\texorpdfstring{Existence of highly nonlinear functions from $\mathbb{Z}_{q}^{m}$ to $\mathbb{Z}_{q}$}{Existence of highly nonlinear functions}} \label{section_highly_nonlinear}

As mentioned in Section \ref{section_introduction}, we establish the existence of functions whose
Fourier-based nonlinearity approaches the optimal
level attained by generalized bent functions in this section. The key idea is quite simple to describe: Let $q_1$ and $q_2$ be two coprime positive integers greater than one, $q=q_1 q_2$, and let $f_{1}: \mathbb{Z}_{q_{1}}^{m} \to \mathbb{Z}_{q_1}$, $f_{2}: \mathbb{Z}_{q_2}^{m} \to \mathbb{Z}_{q_2}$ be two functions. Via Chinese remainder theorem, we may construct a function $f:\mathbb{Z}_{q}^{m} \to \mathbb{Z}_{q}$, which can be viewed as a lift of $f_1$ and $f_2$ to $\mathbb{Z}_{q}^{m}$. More precisely, $f$ is defined as follows:

Decompose $\mathbb{Z}_{q}^{m}$ into $\mathbb{Z}_{q_1}^{m} \times \mathbb{Z}_{q_2}^{m}$ via Chinese remainder theorem. Let $T$ be this isomorphism, sending $x \in \mathbb{Z}_{q}^{m}$ to $(u,v) \in \mathbb{Z}_{q_1}^{m} \times \mathbb{Z}_{q_2}^{m}$, where $u=x \ \mathrm{mod} \ q_1$, $v=x \ \mathrm{mod} \ q_2$. Let $f(x) \in \mathbb{Z}_{q}$ be determined by $f(x) \equiv f_{1}(u) \pmod{q_1}$ and $f(x) \equiv f_{2}(v) \pmod{q_2}$.

A related use of the Chinese remainder theorem appears in
\cite{existence_results}. We do not know whether similar ideas
were used in earlier works. 

We next show that the Fourier coefficients $W_{f}(\chi)$ of $f$ are products of suitable Fourier coefficients of $b_{1} f_1$ and $b_{2} f_2$ for some $b_{i} \in \mathbb{Z}_{q_{i}}$. Hence, by choosing these component functions appropriately, we can construct a function whose nonlinearity is controlled by that of some known functions. More precisely, let $a_{1}$ be determined by $a_{1} \equiv 1 \pmod{q_1}$ and $a_{1} \equiv 0 \pmod{q_2}$; and let $a_{2}$ be determined by $a_{2} \equiv 1 \pmod{q_2}$ and $a_{2} \equiv 0 \pmod{q_1}$. Let $b_{1}=a_{1}/q_{2}$ and $b_{2}=a_{2}/ q_{1}$, determined uniquely modulo $q_{1}$ and $q_{2}$ respectively. Then $\mathrm{gcd}(b_1,q_1)=\mathrm{gcd}(b_2,q_2)=1$. Denote $G=\mathbb{Z}_{q}^{m}$ and $G_{i}=\mathbb{Z}_{q_i}^{m}$ for $i=1,2$. Let $\chi \in \widehat{G}$. Since $G \simeq G_{1} \times G_{2}$, there exists $\chi_{1} \in \widehat{G}_{1}$ and $\chi_{2} \in \widehat{G}_2$ such that $\chi(x)=\chi_{1}(u) \chi_{2}(v)$ for all $x \in G$, see \cite[Lemma 4.3]{Elementary_methods_in_number_theory}. Then we have the following lemma:

\begin{lemma} \label{lemma_fourier_product}
Follow all the notations above and recall that here we set $\zeta_{q}=e^{2 \pi \mathrm{i}/q}$ and $\zeta_{q_{i}}=e^{2 \pi \mathrm{i}/q_{i}}$ for $i=1,2$ as in Definition \ref{def:GBF}. Then $W_{f}(\chi)=W_{b_1 f_{1}}(\chi_1) \cdot W_{b_2 f_2}(\chi_2)$. Let $M(f)$, $M(f_1)$ and $M(f_2)$ be defined as in Equation \eqref{def_Mf}. Then $M(f)=M(b_1f_1) M(b_2f_2)$.
\end{lemma}

\begin{proof}
By the construction of $f(x)$ we have $$f(x) \equiv a_{1} f_{1}(u)+a_{2} f_{2}(v) \equiv b_{1} q_{2} f_{1}(u)+b_{2} q_{1} f_{2}(v) \pmod{q}.$$ Thus
\[
\begin{aligned}
W_{f}(\chi)&=\sum_{x \in \mathbb{Z}_{q}^{m}} \zeta_{q}^{f(x)} \chi(x)=\sum_{u \in \mathbb{Z}_{q_1}^{m}} \sum_{v \in \mathbb{Z}_{q_2}^{m}} \zeta_{q}^{b_{1} q_{2} f_{1}(u)+b_{2} q_{1} f_{2}(v)} \ \chi_{1}(u) \ \chi_{2}(v) \\
&=\left( \sum_{u \in \mathbb{Z}_{q_1}^{m}} \zeta_{q_1}^{b_{1}f_{1}(u)} \ \chi_{1}(u) \right) \cdot \left( \sum_{v \in \mathbb{Z}_{q_2}^{m}} \zeta_{q_2}^{b_{2}f_{2}(v)} \ \chi_{2}(v) \right) \\
&= W_{b_1 f_1}(\chi_1) \cdot W_{b_2 f_2}(\chi_2).
\end{aligned}
\]
The equality $M(f)=M(b_1 f_1) M(b_2 f_2)$ then follows from taking $\chi_1$ and $\chi_2$ to be characters attaining $M(b_1 f_1)$ and $M(b_2 f_2)$.
\end{proof}

As explained above, we choose suitable $f_1$ and $f_2$ to construct $f$ with high nonlinearity. We need the following result:

\begin{result} \cite[Theorem 2]{def_GBF_1985} \label{result_oddmodulus_GBF}
Let $N>1$ be an odd positive integer. Define $f_{0}: \mathbb{Z}_{N} \to \mathbb{Z}_{N}$ by $f_{0}(x)=x^{2}$ for all $x \in \mathbb{Z}_{N}$. Then $f_0$ is generalized bent. A direct computation then yields that $f: \mathbb{Z}_{N}^{m} \to \mathbb{Z}_{N}$ defined by $f(x)=\sum_{i=1}^{m} x_{i}^{2}$ is also generalized bent.
\end{result}

\begin{proof}[Proof of Theorem \ref{thm_main_result_2}]
It follows by definition that $\mu(q,m)=1$ iff there exists a generalized bent function from $\mathbb{Z}_{q}^{m}$ to $\mathbb{Z}_{q}$. Moreover, Parseval's identity guarantees $\mu(q,m) \geq 1$ for all $q \geq 2$. When $q \nequiv 2 \pmod{4}$ or $2 \mid m$, generalized bent functions from $\mathbb{Z}_{q}^{m}$ to $\mathbb{Z}_{q}$ have been constructed in \cite{def_GBF_1985}, so $\mu(q,m)=1 \leq \mu(2,m)$ already holds in this case. Therefore we assume that $q \equiv 2 \pmod{4}$ and $2 \nmid m$ in the following.

We follow the notations in Lemma \ref{lemma_fourier_product} in the context. Write $q=2N$ with $2 \nmid N$ and consider $q_1=2$, $q_2=N$. The case of $q=2$ is trivial, so we may assume that $N>1$ in the following. Recall that $$\mu(q,m)=q^{-m/2} \min_{f:\mathbb{Z}_q^m\to\mathbb{Z}_q} \max_{\chi\in\widehat{\mathbb{Z}_q^m}} |W_{f}(\chi)|=q^{-m/2} \min_{f: \mathbb{Z}_{q}^{m} \to \mathbb{Z}_{q}} M(f).$$ Let $g_1: \mathbb{Z}_{2}^{m} \to \mathbb{Z}_{2}$ be a function such that $M(g_1)=2^{m/2} \mu(2,m)$. Let $g_2: \mathbb{Z}_{N}^{m} \to \mathbb{Z}_{N}$ be defined by $g_{2}(x)=\sum_{i=1}^{m} x_{i}^{2}$ as in Result \ref{result_oddmodulus_GBF}, so $M(g_2)=q_{2}^{m/2}$ since it is generalized bent. Since $\mathrm{gcd}(b_1,q_1)=\mathrm{gcd}(b_2,q_2)=1$, we may define $f_1=b_{1}^{-1} g_1$ and $f_2=b_{2}^{-1} g_{2}$. Construct $f^{*}$ from $f_1$ and $f_2$ as done at the start of this section, then by Lemma \ref{lemma_fourier_product} we have
$$M(f^{*})=M(b_1 f_1) M(b_2 f_2)=M(g_1) M(g_2)=q^{m/2} \mu(2,m).$$
By the definition of $\mu(q,m)$, we have
$$
\mu(q,m)\leq q^{-m/2}M(f^{*})=\mu(2,m),
$$
which completes the proof.
\end{proof}

Corollary \ref{corollary_Schmidt} then follows from the following result:

\begin{result} \cite[Theorem 1]{mu(2}
We have $\displaystyle \lim_{m \to \infty} \ \mu(2,m)=1$.
\end{result}

\section{Conclusion}\label{section_conclusion}

In this paper, we have investigated two problems concerning
generalized bent functions and their applications to
conjectures of Do Duc and Schmidt. First, we proved that
generalized bent functions from $\mathbb{Z}_n$ to
$\mathbb{Z}_h$ do not exist when $n\equiv 2\pmod{4}$
and $4\nmid h$. Our proof combines arithmetic properties
of cyclotomic integers with Fourier autocorrelation
identities. Through the correspondence between generalized
bent functions and group-invariant Butson Hadamard matrices,
this result establishes the necessity of condition~(ii)
in Do Duc's Conjecture~3.1.

We also studied the asymptotic nonlinearity of functions
from $\mathbb{Z}_q^m$ to $\mathbb{Z}_q$. Using the Chinese
remainder theorem and known constructions of generalized
bent functions, we established the inequality
$\mu(q,m)\leq\mu(2,m)$ for all integers $q\geq 2$ and
$m\geq 1$. Combined with Schmidt's result for Boolean
functions, this proves his conjecture that $\displaystyle \lim_{m \to \infty} \mu(q,m)=1$ for every fixed $q\geq 2$.
These results illustrate the distinction between the
exact existence of generalized bent functions and the
asymptotic attainability of optimal Fourier-based
nonlinearity.

\section*{Acknowledgements}

The authors would like to thank an anonymous referee of
their earlier manuscript on the nonexistence of generalized
bent functions \cite{ying_deng2026} for emphasizing the importance of exploring
the connections between generalized bent functions and
other combinatorial structures. This suggestion helped
motivate the broader perspective adopted in the present paper.

During the preparation of this paper, the authors benefited
from the assistance of generative AI tools, particularly
ChatGPT (OpenAI), in exploring and checking the
mathematical arguments and in improving the clarity and organization
of the manuscript. The authors independently reviewed
and verified the mathematical results and relevant references,
and assume full responsibility for the content
of the paper.

\bibliographystyle{plain}
\bibliography{reference}

\end{document}